\documentclass[aps,pra,amsmath,amssymb,reprint,superscriptaddress,tightenlines]{revtex4-2}

\usepackage{graphicx}
\usepackage{dcolumn}
\usepackage{bm}
\usepackage{bbold}
\usepackage[utf8]{inputenc}
\usepackage[T1]{fontenc}
\usepackage{lmodern}

\usepackage{color}
\usepackage{amsthm}
\usepackage{hyperref}

\newcommand{\order}[1]{\mathcal{O}(#1)}

\newcommand{\T}{\mathsf{T}}
\newtheorem{theorem}{Theorem}
\newtheorem{proposition}{Proposition}

\begin{document}

\title{Gaussian optics as a native platform for Gaussian-process sampling}

\author{Aoi Hayashi $^\ddagger$}
\email{a.hayashi@oist.jp}
\affiliation{Okinawa Institute of Science and Technology Graduate University, Onna-son, Okinawa 904-0495, Japan}

\author{Joonsuk Huh $^\ddagger$}
\email{joonsukhuh@yonsei.ac.kr}
\altaffiliation{\\ \hspace{-7pt}$^\ddagger$ These authors contributed equally to this work.}
\affiliation{Department of Quantum Information, Yonsei University, Incheon 21983, Republic of Korea}
\affiliation{Department of Chemistry, Yonsei University, Seoul 03722, Republic of Korea}
\affiliation{Department of Computational Science and Engineering, Yonsei University, Seoul 03722, Republic of Korea}

\author{William J. Munro}
\affiliation{Okinawa Institute of Science and Technology Graduate University, Onna-son, Okinawa 904-0495, Japan}
\author{Kae Nemoto}
\affiliation{Okinawa Institute of Science and Technology Graduate University, Onna-son, Okinawa 904-0495, Japan}


\begin{abstract}
The Gaussian process (GP) is a versatile machine learning model, for which extensive algorithmic development reduces its computational demand. Further efficiency calls for architectural implementations beyond silicon devices; however, it remains open which platform can natively and efficiently implement GPs. In this paper we propose a Gaussian optical implementation of GP sampling. We present three constructions, two of which draw samples with no per-shot arithmetic on the silicon side, and we characterize them against the digital implementation of the same linear-time sampler in latency, per-sample electronics, and indicative resource budgets. We also discuss generalizations to other kernels, including quantum kernels in continuous-variable and discrete-variable (CV-DV) hybrid systems, suggesting that Gaussian optics is a flexible physical platform for implementing GPs.
\end{abstract}

\maketitle

\section{Introduction}
	Many problems in physics, such as simulations, require predictions whose uncertainty can be carried into subsequent calculations.
	One way to do this is to draw samples from a posterior distribution conditioned on the observed data.
	When many samples are required, generating them becomes a substantial computational task, even after the posterior has been determined.
	Gaussian processes (GPs) provide a well-established framework for the purpose \cite{Rasmussen2006} and have been applied to various applications including modeling complex systems, Bayesian optimization and global sensitivity analysis (GSA)\cite{Frigola2013,Lin2024,Frazier2018,Wirthl2023}.

	The GP inference generally requires the matrix inversion of the training covariance matrix with cost $\order{N^3}$, where $N$ is the number of observations.
	Sampling the posterior at $M$ test points introduces further costs;
	once the posterior covariance is available, its dense factorization costs $\order{M^3}$, followed by $\order{M^2}$ arithmetic for each sample.
	Structured kernel interpolation (SKI) and approximate covariance methods can substantially reduce these costs \cite{Wilson2015,Pleiss2018}.
	As another approach, state-space methods allow inference and posterior sampling in $\order{N+M}$ time once the training and test locations are ordered \cite{Nickisch2018, Durbin2002}.

	With efficient classical algorithms available, there is still a question of how best to implement them physically.
	The execution of those efficient algorithms is still limited by the physics of the underlying computing device in various aspects, such as clock frequency and energy \cite{Nikonov2013}.
	This makes the physical implementation worth examining alongside the algorithms themselves.
		
	The design of non-silicon devices specialized for certain computational tasks has been a central interest, known as Beyond CMOS \cite{Nikonov2013}, in computer science to achieve fast and efficient computation, especially for large-scale machine learning.
	Photonic hardware offers several possibilities, from accelerating matrix arithmetic to encoding a computational model directly in an optical system \cite{Zhou2022}.
	Related work on physical photonic computation and inference includes coherent Ising machines, continuous-variable quantum GP regression, photonic probabilistic learning and thermodynamic Bayesian inference \cite{Marandi2014,Clements2017,Das2018,Choi2024,Aifer2024}.
    Especially, many of quantum GPs adopt quantum kernels \cite{Otten2020, Zhou2025} or the Harrow-Hassidim-Lloyd algorithm \cite{Zhao2019}; however, there are generally practical issues in their implementation \cite{Miroszewski2024, Aaronson2015}.
	These approaches motivate a further question: what optical system can natively match the computation in GP sampling so that the measured outputs directly sample a prescribed GP posterior?

	Gaussian optics \cite{Weedbrook2012} may offer such a system.
	It is a subclass of quantum optics where quantum states have a Gaussian form in the Wigner function representation.
	Those states are fixed by the mean vector and covariance matrix, and homodyne detection returns multivariate normal outcomes.
	Gaussian optics thus naturally encodes the mathematical structure of GPs as every distribution in GP regression is a multivariate normal.
	Therefore GP sampling is potentially performed by measuring a Gaussian state that encodes the posterior \cite{Bondesan2021}; however this idea has not yet been translated into a concrete form, and the practical challenge is to construct that state efficiently and determine the resources required to sample from it.

	Here we develop a Gaussian optical implementation of posterior sampling for a one-dimensional Matérn-$1/2$ GP using linear SKI.
	Classical preprocessing determines the posterior parameters and compiles them into an optical circuit that can be reused for repeated sampling.
	We consider three optical constructions, two of which require no per-shot arithmetic operations in the silicon device, followed by the analysis of the resource requirements of these three constructions, including the classical preprocessing needed to configure them.
	We then compare them to the classical digital computer implementation in time complexity, latency, CPU time, cost of necessary pre-computation, energy consumption, and so on.
 	We also discuss extensions to other kernels and the further questions that arise when non-Gaussian resources are introduced.

	We begin with a brief review of GP regression and structured kernel interpolation in Sec.~\ref{sec:preliminaries}.
	We then introduce the optical sampling circuits and analyse their resource requirements in Sec.~\ref{sec:GaussianImplementation}.
	Finally, Sec.~\ref{sec:discussion} considers extensions to other kernels and the prospects for practical implementation.

\section{Gaussian processes}\label{sec:preliminaries}
	A GP is a collection of random variables, any finite set of which has a joint Gaussian distribution \cite{Rasmussen2006}.
	Throughout, $\mathcal{N}(\mu,\Sigma)$ denotes the Gaussian distribution with mean $\mu$ and covariance $\Sigma$, the statement $y\sim\mathcal{N}(\mu,\Sigma)$ says that $y$ follows it, and $\mathcal{N}(y;\mu,\Sigma)$ denotes the value of its density at the point $y$; inside $\mathcal{N}$ the evaluation point is separated from the parameters by a semicolon, while the bar is reserved for genuine conditioning, as in $p(\cdot\,\vert\,\cdot)$.

	The GP on a 1D regression problem works as follows.
	We are given a training dataset $\{(X_j, Y_j)\}_{j=1}^N$, where $X_j, Y_j\in \mathbb{R}$.
	The object of inference is a latent function $f=(f(X_1),\dots,f(X_N))\in\mathbb{R}^N$, but each observation is assumed to be the corresponding function value corrupted by independent Gaussian noise, $Y_j = f(X_j) + \varepsilon_j$ with $\varepsilon_j\sim\mathcal{N}(0,\sigma^2)$.
	The zero-mean Gaussian prior $p(f \vert X) = \mathcal{N}(f; 0, K_X)$ is adopted, where $K_X$ is the kernel matrix whose $(i,j)$ entry is given by a kernel function $k(X_i, X_j)$, leading to $p(Y \vert X, \sigma) = \mathcal{N}(Y ; 0,\ \sigma^2I + K_X)$.

	When test inputs $X^*_j$ $(j=1, 2, \cdots, M)$ are given, our task is to infer $f^* = f(X^*)$.
	Then, conditioning the joint Gaussian of $(f^*, Y)$ on $Y$ yields the posterior predictive distribution $p(f^* \vert X^*, X, Y, \sigma) =  \mathcal{N}(\mu^*, \Sigma^*)$, with $\mu^*$ and $\Sigma^*$ being
	\begin{align}
		\mu^* &= K_{X^*, X}\tilde{K}_X^{-1}Y,\label{eq:postmu}\\
		\Sigma^*&= K_{X^*} - K_{X^*, X}\tilde{K}_X^{-1}K_{X, X^*}\label{eq:postsigma}
	\end{align}
	
    Here, we have used the notations $(K_{A, B})_{i,j} = k(A_i, B_j)$, $K_A = K_{A, A}$ and $\tilde{K}_A = \sigma^2I + K_A$ for input vectors $A, B$.
	The mean $\mu^*$ and the covariance $\Sigma^*$ are the inference result and its uncertainty, respectively.

	\subsection{Structured kernel interpolation}\label{sec:SKIsub}
		The direct computation of $\mu^*$ and $\Sigma^*$ requires the matrix inversion $\tilde{K}_X^{-1}$, whose computational complexity scales cubically, $\order{N^3}$, with respect to the number of training points $N$.
		The direct computation is thus not scalable, suggesting the use of an approximation method.

		The structured kernel interpolation (SKI) method \cite{Wilson2015} has been proposed for large-scale GPs.
		This method is summarized in Appendix~\ref{appendix:SKI}, but
		the core idea is (i) to define a structured kernel matrix $K_U$ of size $n$ and (ii) to approximate $K_X$ by interpolating from $K_U$ with a sparse matrix $W \in \mathbb{R}^{N\times n}$, that is,
		\begin{equation}\label{eq:ski1}
			K_X \approx WK_UW^\T,
		\end{equation}
		and similarly,
		\begin{equation}\label{eq:ski2}
			K_{X^*} \approx W_*K_UW_*^\T,\quad K_{X^*, X} \approx W_*K_UW^\T,
		\end{equation}
		where $W_*\in\mathbb{R}^{M\times n}$ is another sparse matrix.

		The structured kernel $K_U$ may be defined over a 1D grid $U$ of length $n$: each cell with edges $U_j$ and $U_{j+1}$ $(j=0, \cdots, n-2)$ has the same width $\Delta u = U_{j+1} - U_j$.
		In such a case, the kernel $K_U$ becomes a Toeplitz matrix, i.e., $(K_U)_{i,j}=(K_U)_{i+1,j+1}$, for shift-invariant kernels.
		Exploiting this structure, the SKI allows us to bypass the direct matrix inversion of cost $\order{N^3}$ and reduce it to $\order{N + n\log n}$ via the fast Fourier transformation and the iterative solving methods for linear equations \cite{Wilson2015}.
		We do not take the same approach in this paper, while we will exploit the Toeplitz structure below.

	\subsection{Sampling from the posterior distribution}\label{sec:samplingsub}
		Sampling from the posterior Gaussian distribution $\mathcal{N}(\mu^*, \Sigma^*)$ is also computationally demanding in general.
		To sample a random variable $\zeta \sim \mathcal{N}(\mu^*, \Sigma^*)$ directly, the Cholesky decomposition of $\Sigma^*$ is required, as
		\begin{equation}\label{eq:CD}
			\zeta = \mu^* + \sqrt{\Sigma^*}\xi,\ \ \xi \sim \mathcal{N}(0, I).
		\end{equation}
		The Cholesky decomposition to compute $\sqrt{\Sigma^*}$ costs $\order{M^3}$.
	        This becomes a huge bottleneck when it is required to make predictions on many different sets of test inputs, such as in GSA \cite{Wirthl2023}.
	        
            Several methods have been proposed to alleviate this bottleneck.
	        The cubic cost can be reduced to a linear cost with respect to $M$ by the pathwise conditioning \cite{Wilson2021}, while the total cost still bears multiplicative and additive overheads with respect to $N$.
	        Sampling from the GP posterior is then carried out even more efficiently by low-rank matrix approximation \cite{Pleiss2018, Shmueli2024}, resulting in the totally linear scaling $\order{N+M}$.

		Since linear scaling is already attainable at the algorithmic level, our interest lies in a linear-time sampler that can be implemented natively in Gaussian optics.
		In the next section we observe that, for the Matérn-1/2 kernel under SKI, the posterior admits an exact linear-time sampler through its sparse inverse of the kernel matrix, which is a classically standard construction \cite{Lindgren2011}, and that precisely this construction compiles into an efficient Gaussian-optical implementation.

\section{Gaussian optical algorithm}\label{sec:GaussianImplementation}
	We henceforth work within the SKI model, treating the approximations (\ref{eq:ski1})--(\ref{eq:ski2}) as equalities.
	All posterior quantities $(\mu^*,\Sigma^*)$ from here on belong to this SKI model.
	Exact sampling in this paper always means exact with respect to this SKI posterior.
	The residual gap to the original kernel is the standard SKI interpolation error, which decreases as the number of grid points increases.
	Unless explicitly stated, we consider the linear interpolation method \cite{Wilson2015}, which yields an interpolation matrix $W$ with only two nonzero entries in each row.
    
	We take the kernel to be Mat\'ern-(1/2) on the regular grid $U$.
	This kernel function $k(x_i, x_j)$ is given by $s^2\exp(-\lvert x_i - x_j\rvert/\ell_\text{c})$ for 1D data points $x_i$ and $x_j$ with hyperparameters $s$ and $\ell_\text{c} > 0$.
	
    	\subsection{Structural reduction and the numerical sampler}\label{sec:reduction}
		The kernel matrix $K_U$ on the regular grid $U$ is known to have the inverse in the tridiagonal form (see Appendix~\ref{appendix:kernel} and Refs.~\cite{Allevius2018, Lindsey2004}).
		We may refer to the inverse of the kernel matrix as the precision matrix.
        		Define the data-augmented grid precision matrix
	        \begin{equation}\label{eq:Q}
	            Q \;=\; K_U^{-1} + \sigma^{-2}\, W^\T W ,
	        \end{equation}
	        an $n\times n$ symmetric positive-definite matrix.
	        Since each row of $W$ has only two adjacent nonzero entries, $W^\T W$ is tridiagonal as well, and so is $Q$.
	        The posterior moments (\ref{eq:postmu})--(\ref{eq:postsigma}) are then given as follows:
	        \begin{proposition}\label{prop:red}
	        Under (\ref{eq:ski1})--(\ref{eq:ski2}),
	        \begin{align}
	            \Sigma^* &= W_*\, Q^{-1} W_*^\T, \label{eq:redSigma}\\
	            \mu^* &= \sigma^{-2}\, W_*\, Q^{-1} W^\T Y. \label{eq:redmu}
	        \end{align}
	        \end{proposition}
	        \noindent The proof is a matrix-inversion (Woodbury) identity (Appendix~\ref{appendix:reduction}).
	        The dense $M\times M$ covariance is thus generated by the sparse $n\times n$ precision $Q$, whose Cholesky factor $L$ in $Q=LL^\T$ is bidiagonal and is obtained in $\order{n}$ by the Thomas recursion \cite{Thomas1949},
	        \begin{equation}\label{eq:thomas}
	            d_0=\sqrt{Q_{00}},\quad \ell_i=\frac{Q_{i,i-1}}{d_{i-1}},\quad d_i=\sqrt{Q_{ii}-\ell_i^2},
	        \end{equation}
	        with $L_{ii}=d_i$ and $L_{i,i-1}=\ell_i$.

        		\begin{figure*}[t]
			\centering
			\includegraphics[width=15cm]{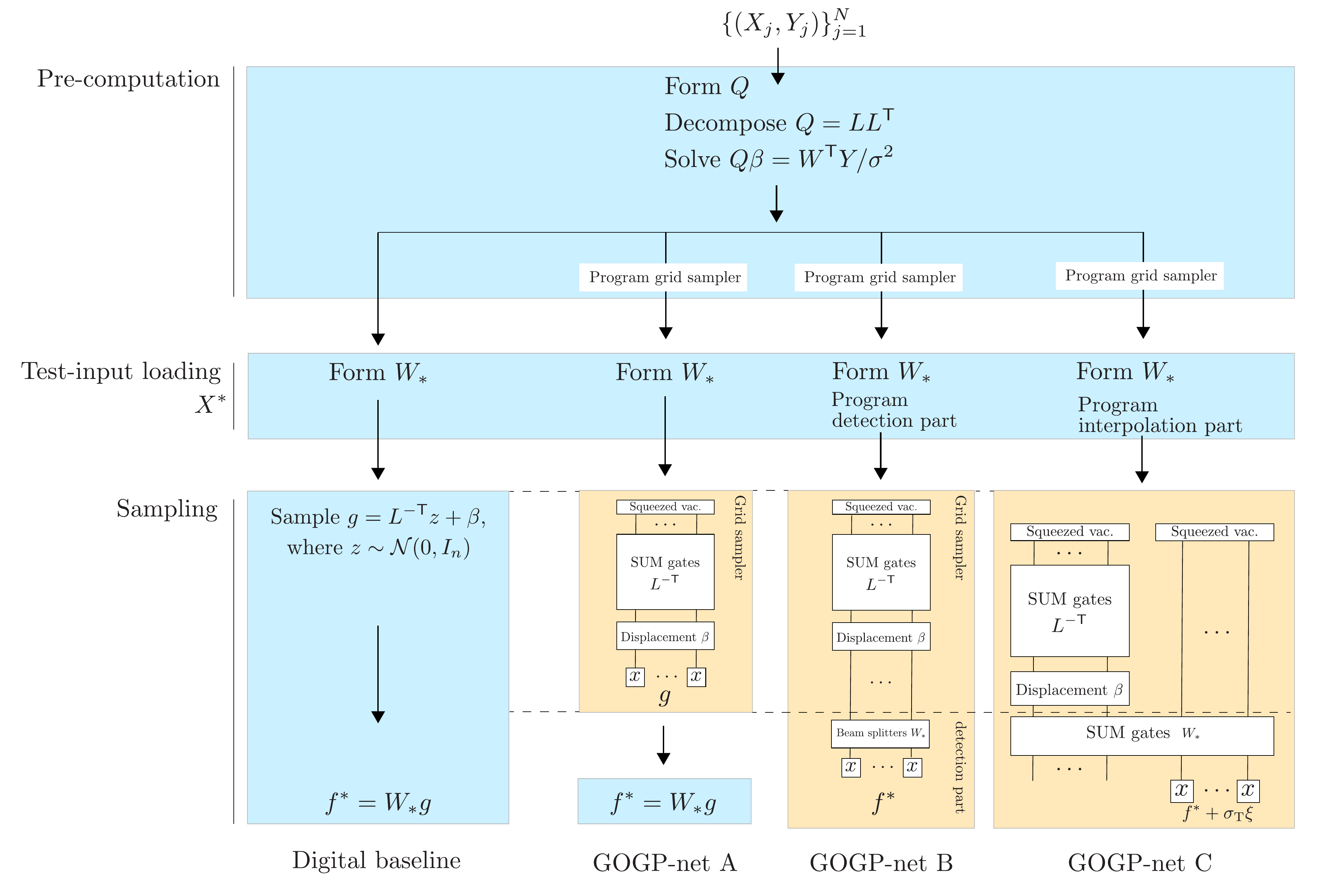}
			\caption{A schematic flowchart of our sampling algorithm (the leftmost column) and its optical implementations. The blue areas indicate operations performed in a digital computer, and the orange areas indicate optical computation. The first column (Digital baseline) is the fully digital implementation of the algorithm. The GOGP-net A uses the optical grid sampler that outputs a random variable $g$, which is mapped to $f^*$ by digital computation. The GOGP-net B is the optical grid sampler with the beam splitter readout: the optical system directly outputs $f^*$, although there are limitations in the test input set that can be processed at the same time (see the main text). The GOGP-net C shows another optical variant using the SUM-gate readout. This variant outputs the noisy sample $f^* + \sigma_\mathsf{T}\xi$, which can be used for observation-noise aware GPs by setting $\sigma_\mathsf{T}=\sigma$, as demonstrated in Fig.~\ref{fig:demo}.}\label{fig:flowchart}
		\end{figure*}

		Proposition \ref{prop:red} reduces posterior sampling to linear algebra with the sparse matrix $Q$.
		It suggests the following three‑stage sampler (see the classical baseline column in Fig.~\ref{fig:flowchart}); the stages differ in how often they run and in which data they touch.
		\begin{itemize}
	            \item \underbar{Pre-computation stage (once per dataset)}
	            \item[] Assemble $Q$, factor it as $Q=LL^\mathsf{T}$, and solve a linear system $Q\beta = W^\mathsf{T}Y/\sigma^2$ for $\beta$. This stage touches the training data only and costs $\order{N + n}$.
	            \item \underbar{Test-input loading stage (once per test set)}
	            \item[] Form $W_*$ at cost $\order{M}$. Nothing else depends on the test inputs.
	            \item \underbar{Sampling stage (once per sample)}
	            \item[] Draw $z\sim\mathcal{N}(0,I_n)$, solve the bidiagonal system $L^\T u = z$ for $u$ by the parallel cyclic reduction at time $\order{\log_2 n}$, and output
	            \begin{equation}\label{eq:zeta}
	                \zeta \;=\; W_*(\beta+u) = \mu^* + W_*\, u
	            \end{equation}
	            with cost $\order{n + M}$.
	        	\end{itemize}
	        	Since $\mathrm{Cov}(u) = L^\mathsf{-T}L^{-1} = Q^{-1}$, we have $\mathbb{E}[\zeta] = W_*\beta = \mu^*$ and $\mathrm{Cov}(\zeta) = W_*Q^{-1}W_*^\mathsf{T} = \Sigma^*$, so $\zeta$ is an exact draw of the latent $f^* \sim \mathcal{N}(\mu^*, \Sigma^*)$ by Proposition \ref{prop:red}.
	        	The sampling stage is the only stage repeated when many samples are drawn; $\beta$ is never recomputed.
		This algorithm is depicted in the leftmost column of Fig.~\ref{fig:flowchart}.

	        As a classical algorithm this coincides with the standard Gaussian Markov random field sampling with sparse precision matrices \cite{Lindgren2011}.
	        The main contribution of this work is thus the observation that precisely this formulation compiles into a Gaussian-optical Gaussian process network --- GOGP-net --- as we now show.

	\subsection{Optical compilation}\label{sec:optical}
		In this section, we present an optical implementation for the GP sampling and its variants, each of which has pros and cons. 
		We first introduce an optical circuit for sampling $g$ (we refer to it as the \emph{grid posterior sampling}), which achieves the sampling of $\zeta = f^*$ with the help of classical computation of cost $\order{M}$.
		The two fully optical variants will be then built on it later.
			        
        		We use the convention $\hat{x}=(\hat{a}+\hat{a}^\dagger)/\sqrt{2}$, $[\hat{x},\hat{p}]=i$, so that the vacuum has $\mathrm{Var}(\hat{x})=1/2$ and the scaled quadrature $\sqrt{2}\,\hat{x}$ of a vacuum mode is a standard normal, which is the circuit's only source of randomness.
        		Each step of the sampling strategy shown above has an exact optical counterpart: the single-mode squeezer $S(r)$ maps $\hat{x}\mapsto e^{-r}\hat{x}$; the two-mode SUM gate \cite{Lloyd1999} $\mathrm{SUM}_{j\to k}(g_c)$ maps $\hat{x}_k\mapsto \hat{x}_k+g_c\,\hat{x}_j$ while leaving the source position quadrature undisturbed; the displacement $D(\alpha)$ shifts $\hat{x}\mapsto\hat{x}+\sqrt{2}\,\mathrm{Re}\,\alpha$; and position homodyne reads out $\hat{x}$.
		
		\subsubsection{Grid posterior sampling}\label{sec:gridsampler}
			We begin with the base circuit, which the two later variants are built upon.
	        		GOGP-net compiles the grid posterior sampling of $g$ on top of the pre-computation stage.
			The whole algorithm is summarized as GOGP-net A in Fig.~\ref{fig:flowchart} (the second column from left).
	        		The optical circuit on $n$ modes $\mathsf{U}$ runs four steps:
		        \begin{itemize}
		        		\item[(S1)] Squeezed vacuum inputs with squeezing parameters being $r_i=\ln(d_i/\sqrt{2})$ on the $i$-th grid mode $\mathsf{U}_i$.
		        		\item[(S2)] SUM gates with couplings $b_i$, which realize the inverse map $\hat{x}_\mathsf{U}\mapsto\sqrt{2}\,L^{-\T}\hat{x}_\mathsf{U}$ together with (S1) (see Appendix~\ref{appendix:CR}).
				\item[(S3)] Displacement gates with shift parameters being $\beta_i/\sqrt{2}$.
		            	\item[(S4)] Position homodyne measurements on all the grid modes: each shot returns the classical vector $g\sim\mathcal{N}(\beta,Q^{-1})$.
		        \end{itemize}
		        This optical circuit performs the sampling of $g$, which is now classically modified to be $f^*$ efficiently:
		        \begin{align}\label{eq:projections}
		        		f^{*}&=W_{*}\,g \quad (\text{with cost $\order{M}$}).\nonumber\\
		        \end{align}
		       This protocol thus states the following:
			\begin{theorem}[Sampling statistics of GOGP-net]\label{thm:sample}
		        		Each shot returns $g\sim\mathcal{N}(\beta,Q^{-1})$, exactly, and successive shots are independent.
		        		Consequently the interpolated value (\ref{eq:projections}) obeys $f^*\sim\mathcal{N}(\mu^*,\Sigma^*)$.	        \end{theorem}
	        		\noindent The proof is a covariance propagation through the circuit (Appendix~\ref{appendix:optics}).
	        
			In the step (S2), we do not directly load $L^{-\mathsf{T}}$, but efficiently implement it through the back-substitution or the cyclic reduction technique (see Appendix~\ref{appendix:CR}).	
			The back-substitution is implemented with $(n-1)$ SUM gates in $(n-1)$ depth, while the cyclic reduction requires only $\approx 2\log_2 n$ depth with $2(n-1)$ SUM gates.

	        		There are two characteristics in this optical implementation.
	        		First, due to the clean separation of cost in the algorithm shown in Sec.~\ref{sec:reduction}, every parameter is fixed at the pre-computation stage; nothing is reprogrammed between shots, even when new test points are considered.
			Thus, once an optical device for GOGP-net A is built, it will be versatile.
			Second, because the displacement gates sit immediately before the homodyne detectors, they may be omitted altogether and absorbed as constant offsets $\beta$ in the detector calibration: the offsets are set once per dataset, so the mean shift incurs no per-shot classical arithmetic.
			Shifting each outcome digitally is also possible, but costs $\order{n}$ additions per shot, which the calibration route bypasses.

			However, this optical implementation requires access to classical processors at each shot.
			The following two variants remove this per-shot classical step, in two different ways.
		
		\subsubsection{Beam-splitter interpolation}\label{sec:BSinterp}
			The first variant (GOGP-net B in Fig.~\ref{fig:flowchart}) performs the interpolation optically, using beam splitters right before the measurement.
			Assume a test point $x_j^*\in\mathbb{R}$ is interpolated with grid points $U_{a_j}$ and $U_{a_j+1}$ and a weight $w_j$, meaning that $f^*_j = w_j g_{a_j} + (1- w_j) g_{a_j+1}$ for a sample $g$ from the optical grid sampler.
			This interpolation can be performed with a single beam splitter, which transforms the position quadratures $(\hat{x}_{\mathsf{U}_{a_j}}, \hat{x}_{\mathsf{U}_{a_j+1}}) \mapsto$
			\begin{equation}
				\left(\frac{w_j \hat{x}_{\mathsf{U}_{a_j}} + (1-w_j)\hat{x}_{\mathsf{U}_{a_j+1}}}{N_j}, \frac{-(1-w_j) \hat{x}_{\mathsf{U}_{a_j}} +w_j\hat{x}_{\mathsf{U}_{a_j+1}}}{N_j}\right),
            \end{equation}
			where $N_j = \sqrt{w_j^2 + (1-w_j)^2}$.
			Thus, the measurement on the $a_j$-th grid mode draws a value $g_j'$ whose rescaled one $N_j g'_j$ follows $\mathcal{N}(\mu^*_j, \Sigma^*_{j,j})$, where this rescaling can be performed optically with a squeezing gate.
			Equivalently, the rescaling can also be absorbed into the homodyne detector calibration by adjusting the local-oscillator amplitude, which needs to be updated only when a new test input set is considered.
			By construction, this beam splitter always acts on neighboring modes only.
			By aligning those $\order{M}$ beam splitters, one can thus sample $f^*$ directly from the optical circuit, enabling one to perform the GP sampling without the help of classical processing at each shot.
			This is summarized in Fig.~\ref{fig:flowchart} (the third column from left, GOGP-net B).

			We here note that this approach has a couple of limitations.
			First, the number of test points processed in the same shot is limited.
			As we combine two modes per beam splitter, a single shot returns at most $\lfloor n/2\rfloor$ test values, and possibly fewer when interpolation cells overlap.
			Second, as a beam splitter consumes both grid modes of an interpolation cell and adjacent cells share a grid mode, only test points whose cells are pairwise disjoint can be combined in the same shot without feedforward operation.
			Hence one may instead process such test points in separate shots.
			This splitting, however, changes the statistics of the output: the correlations between test points processed in different shots are lost, as independent shots use independent grid samples $g$.

			These two limitations can be relaxed by using a finer grid.
			The per-shot cap $\lfloor n/2\rfloor$ grows with $n$.
			Refining $U$ also reduces the chance for interpolation cells to be shared.
			The grid refinement thus trades static optical resources for readout parallelism.
			It also improves the SKI approximation itself.

	        \subsubsection{SUM-gate interpolation}\label{sec:SUMinterp}
\begin{figure}[t]
			\centering
			\includegraphics[width=7.8cm]{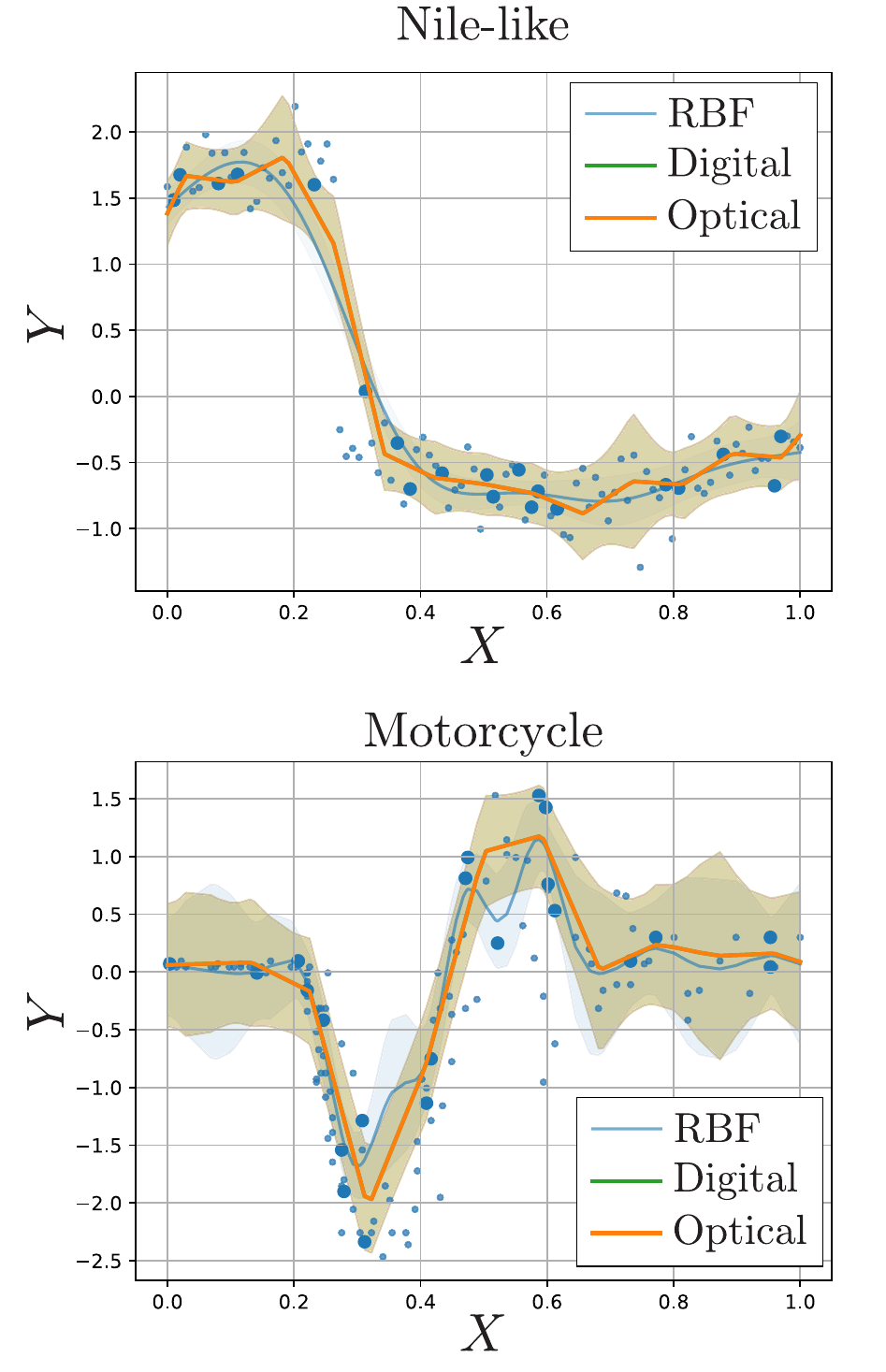}
			\caption{Demonstration of the GOGP-net C. Large and small blue dots represent training and testing data points. The solid curves represent $\mu^*$ at the data points, while shaded areas indicate the associated $\sqrt{\Sigma^*_{j,j} + \sigma_\mathsf{T}^2}$. Green and orange correspond to the digital implementation and the numerical simulation of GOGP-net C, respectively. We also plot a GP result with the radial basis function (RBF) kernel \cite{Rasmussen2006} (colored blue) as a reference. Green and orange curves and the associated shades coincide perfectly.
		        }
		        \label{fig:demo}
		\end{figure}

		        Motivated by these limitations, we now introduce another variant of the optical GP sampler with more flexibility in the test points than GOGP-net B.
		        It is depicted in the rightmost column (GOGP-net C) of Fig.~\ref{fig:flowchart}.
		        In this variant, in addition to the grid modes, we have $M$ test modes $\mathsf{T}$, which are initialized to squeezed vacua.
		        The squeezing parameter $r_\mathsf{T}$ will be discussed later.
		       	On the grid modes, we implement the same grid posterior sampler.
			After it, we apply $2M$ SUM gates over the grid and test modes, whose total action on the position quadrature is given by
			\begin{equation}
				(\hat{x}_\mathsf{U}, \hat{x}_\mathsf{T}) \mapsto (\hat{x}_\mathsf{U}, W_*\hat{x}_\mathsf{U} + \hat{x}_\mathsf{T})
			\end{equation}
		        (see Appendix~\ref{appendix:SUMinterp} for the construction).
		        Thus, the Gaussian statistics of the test modes has mean $\mathbb{E}[W_*\hat{x}_\mathsf{U} + \hat{x}_\mathsf{T}] = W_*\beta$ and covariance $W_*Q^{-1}W_*^\mathsf{T} + e^{-2r_\mathsf{T}} I_M/2$, that is, the output distribution is $\mathcal{N}(\mu^*, \Sigma^* + \sigma_\mathsf{T}^2I_M)$.
		        Here, $\sigma_\mathsf{T} = e^{-r_\mathsf{T}}/\sqrt{2}$ broadens the posterior covariance, which calls for large squeezing; the achievable $r_\mathsf{T}$ is physically limited.
		        If one wants to perform GPs with observation errors, this vacuum noise $\sigma^2_\mathsf{T}$ can be used to load the errors (as we demonstrate in Fig.~\ref{fig:demo}, which will be explained later).
		         
		        Although this variant does not implement the exact latent posterior distribution $\mathcal{N}(\mu^*, \Sigma^*)$ due to the physical limit on $r_\mathsf{T}$, it offers full flexibility in the test inputs.
		        One can perform the GP sampling on arbitrary test inputs, meaning that the limitations in GOGP-net B do not appear in this variant, GOGP-net C.

		        We validate GOGP-net C numerically with the observation error loaded in $\sigma_\mathsf{T}$, i.e., we set $\sigma_\mathsf{T} = \sigma$, so that each shot is an exact draw of the noisy predictive distribution of $Y^*$.
		        We performed the simulation on two datasets: the Nile-like and Motorcycle datasets.
		        The Nile-like dataset is artificially generated from a synthetic function based on the annual Nile-flow record \cite{Durbin2012}; the Motorcycle dataset is Silverman's motorcycle-crash data \cite{Silverman1985}, a real-world benchmark.
		        We set $n=15$ and $M=100$ for the Nile-like dataset and, for the motorcycle dataset, $n=13$ and $M=133$.
		        The detailed simulation setting is shown in Appendix~\ref{appendix:simulation}.

		        Fig.~\ref{fig:demo} shows the numerical simulation.
		        We see that the digital implementation and the simulation of the SUM-gate variant result in the same $\mu^*$ and $\sqrt{\Sigma^*_{j,j} + \sigma_\mathsf{T}^2}$, meaning that the proposed optical compilation is correct.
		        We also observe that, compared with the RBF kernel, the Mat\'ern-(1/2) kernel with the SKI has kinks at the grid points.
		        This difference is a kernel-choice effect and not a defect of the model.
		        We will discuss the generalization of our algorithm to load different kernels in Sec.~\ref{sec:discussion}.

		        We summarize these three variants.
		       	GOGP-net A optically implements the grid posterior sampler that samples the joint $g\sim\mathcal{N}(\beta,Q^{-1})$ exactly and forms $f^*=W_*g$ with $\order{M}$ per-shot classical operations.
			GOGP-net B samples $f^*$ exactly and jointly for a cell-disjoint test subset of size at most $\lfloor n/2\rfloor$ per shot, and only marginally across shots.
			GOGP-net C samples $\mathcal{N}(\mu^*,\Sigma^*+\sigma_\mathsf{T}^2I_M)$ for arbitrary test sets.
			One should therefore adopt one of the variants, depending on the main purpose and the hardware requirement, which we will discuss in the next section.

	\subsection{Resource and architectural analysis}\label{sec:CRmain}
		We here show the optical resource amount required in each optical algorithm.
		The grid posterior sampler consists of $n$ squeezed vacua with different squeezing parameters, $\order{n}$ SUM gates, $n$ displacement gates, and $n$ homodyne measurements.
		When the cyclic reduction is used for arranging the SUM gates, the whole circuit depth is $\approx 2\log_2 n$, which requires long-range couplings as shown in Appendix~\ref{appendix:CR}.
		Strictly nearest-neighbor hardware then may not admit parallel gain by the cyclic reduction, suggesting us to fabricate optical devices with the specific connectivity required for the cyclic reduction.

	      	We define the per-shot resource-photon budget as
	        \begin{equation}\label{eq:energy}
	            N_\text{res} \;=\; \sum_{i=1}^{n}\sinh^2 r_i^\text{(S1)}
	            + 2\sum_j \sinh^2r^\text{(S2)}_j
	            \;+\; \frac{1}{2}\lVert\beta\rVert^2,
	        \end{equation}
	        where $r_i^\text{(S1)} = \ln(d_i/\sqrt{2})$ used in the step (S1), $r^\text{(S2)}_j$ is the squeezing parameter of the squeezing gates required for the SUM gates (S2).
	        The three terms count the photons supplied in the squeezed-vacuum inputs, the squeezing resources used to implement the SUM gates, and the optical displacements \cite{Walls1994}.
	        The pre-factor of the second term comes from the Bloch-Messiah decomposition of the SUM gate \cite{Tzitrin2020}.
	        $N_\text{res}$ is a meaningful measure of the photons the circuit uses; it is neither the photon number remaining in the final optical state nor a wall-plug energy estimate.
	        When the displacements are absorbed in the detector calibration (Sec.~\ref{sec:gridsampler}), the third term is not incurred optically and is dropped from the budget.
	        
	        This value of $N_\text{res}$ depends on the problem at hand.
	   	For example, the parameters used in the demonstration of Fig.~\ref{fig:demo} are summarized in Table~\ref{table:optical_params} in Appendix~\ref{appendix:simulation}.
	       	In the main text, we focus on the associated optical budget $N_\text{res}$, which is shown in Table~\ref{table:N_res}.
		The budget depends strongly on the dataset: the Nile-like dataset requires several times more resources than the Motorcycle dataset.

		\begin{table}[tb]
		\centering
		\begin{tabular}{|r||c|c|}
			\hline
			data & Nile-like & Motorcycle \\
			& ($n=15, M=100$) & ($n=13, M=133$)\\\hline\hline
			(GOGP-net A) $N_\text{res}^\text{(sq.)}$ & 50.3 & 11.7\\
			$N_\text{res}^\text{(dis.)}$ & 3.60 & 1.87\\\hline
			(C, additional) $N_\text{res}^\text{(sq.)}$ & 309 & 93.7\\
			\hline\hline
			data & Nile-like & Motorcycle \\
			& (rescaled) & (rescaled)\\\hline\hline
			(GOGP-net A) $N_\text{res}^\text{(sq.)}$ & 16.1 & 7.09\\
			$N_\text{res}^\text{(dis.)}$ & 93.0 & 11.8\\\hline
			(C, additional) $N_\text{res}^\text{(sq.)}$ & 277 & 55.7\\
			\hline
		\end{tabular}
		\caption{The optical budget required for the demonstrations on the Nile-like and Motorcycle datasets. $N_\text{res}^\text{(sq.)}$ and $N_\text{res}^\text{(dis.)}$ indicate the sum of the first and second terms and the third term respectively. In each row, the GOGP-net variant in use is specified: A or C. GOGP-net C requires additional resources presented in the associated row.}\label{table:N_res}
		\end{table}

	        For the grid sampler part of GOGP-net, another observation is that $N_\text{res}$ is dominated by the squeezed-vacuum inputs, whose parameters are set by the Cholesky pivots $d_i$ of $Q$ since $r^\text{(S1)}_i = \ln(d_i/\sqrt{2})$.
	        The hyperparameter $\sigma$, which is typically small, affects it strongly through $Q = K_U^{-1} + W^\mathsf{T}W/\sigma^2$; for small $\sigma$, the second term's eigenvalues may be large, requiring high squeezing power.
	        This can be mitigated by rescaling quantities as follows:
	        \begin{eqnarray}
	            Q &\mapsto& Q' = \sigma^2Q,\\
	            W_* &\mapsto& W_*' = \sigma W_*, \\
	            \beta &\mapsto& \beta' = \beta / \sigma.
	        \end{eqnarray}
	        This rescaled setting requires less squeezing for both datasets as shown in Table~\ref{table:N_res} (and Table~\ref{table:optical_params} in Appendix~\ref{appendix:simulation}), while the drawback can be seen in the energy requirement for the displacement gates.
	        This penalty is, however, only nominal.
	        As the displacements are placed immediately before the detectors, noted in Sec.~\ref{sec:gridsampler}, the drawback effect can be absorbed as constant readout offsets.
	        With that convention the rescaling reduces the optical budget for typical $\sigma < 1$.
	        More generally, one may rescale by, instead of the natural choice $\sigma$, a free factor, and optimize it in the pre-computation stage to minimize the optical budget $N_\text{res}$.

		In GOGP-net B, the additional resource is the $\order{M}$ beam splitters and $\order{M}$ squeezing gates (at most $\lfloor n/2\rfloor$ per shot), which can be aligned in constant depth.
		These squeezing gates for rescaling require extra energy in addition to the grid sampler circuit (unless the gains $N_j$ are folded into the detector calibration, discussed in Sec.~\ref{sec:BSinterp}).
		When the linear interpolation is carried out, the squeezing parameter $r$ is bounded from above by $r = \frac{1}{2}\ln 2 \approx 0.347$, which corresponds to 0.125 photons, meaning that this additional energy is small.
		However, when one needs to run several times to process different test points individually, the amount of energy consumed increases linearly with the number of repetition.

		In GOGP-net C, it additionally requires $M$ squeezed vacua and $2M$ SUM gates, where the interpolation part with those SUM gates has a depth $\leq 2M$.
		This variant costs additional energy as we have squeezed vacua and squeezing gates required for the SUM gates.
		For the demonstration of Fig.~\ref{fig:demo}, the additional cost is summarized in Table~\ref{table:N_res};
		in the rescaled setting, the additional cost is $N_\text{res}^{\text{(sq.)}}/M \approx 2.77$ photons per test mode in total for Nile-like, and $0.419$ for Motorcycle.

	        \begin{table*}[t]
	        \caption{Summary of the characteristics of different sampling algorithm implementations: digital, GOGP-net with the BS interpolation circuit, and GOGP-net with the SUM-gate interpolation circuit.}
	        \label{tab:comparison}
	        \centering
	        \newcommand{\tcell}[1]{\parbox[t]{0.24\textwidth}{\raggedright #1\vspace{2pt}}}
	        \newcommand{\tlab}[1]{\parbox[t]{0.16\textwidth}{\raggedright #1\vspace{2pt}}}
	        \def\arraystretch{1.6}
	        \begin{tabular}{llll}
		        \hline\hline
		        & \tcell{Digital baseline} & \tcell{GOGP-net B \\ (BS interpolation)} & \tcell{GOGP-net C \\(SUM-gate interpolation)} \\
		        \hline
		        \tlab{Output statistics}
		        & \tcell{$\mathcal{N}(\mu^*, \Sigma^*)$}
		        & \tcell{$\mathcal{N}(\mu^*, \Sigma^*)$ exactly, provided the test points have pairwise-disjoint interpolation supports; across shots, only the marginals are correct}
		        & \tcell{$\mathcal{N}(\mu^*, \Sigma^* + \sigma^2_\mathsf{T}I_M)$} \\
		        \tlab{Pre-computation, per problem}
		        & \tcell{$\order{N+n}$ (digital computation); $\order{n}$ time (sampling stage compilation)}
		        & \tcell{$\order{N+n}$ (digital computation); $\order{n}$ (grid-sampler compilation)}
		        & \tcell{Same as BS variant} \\
		        \tlab{Test-input loading, per test set}
		        & \tcell{$2M$ weights}
		        & \tcell{Compilation for $\leq M$ BSs and $M$ squeezers and calibration of $M$ detectors.}
		        & \tcell{Compilation for $M$ squeezed vacua and $2M$ SUM gates} \\
		        \tlab{Per-sample electronics}
		        & \tcell{$\order{n}+3M$ arithmetic computation}
		        & \tcell{$M$ homodyne measurements; no arithmetic computation}
		        & \tcell{Same as BS variant} \\
		        \tlab{Computational time in sampling stage ($n=10^4, M=100$)}
		        & \tcell{${\approx}667$ ns (sequential); $\approx 1.7\,$ns (cyclic reduction)}
		        & \tcell{${\approx} 2.0$ ns (sequential); $\approx 5.2$ ps (cyclic reduction)}
		        & \tcell{Grid-sampler time + $2M$ layers at most; about $45.2$ ps in total (cyclic reduction)} \\
		        \tlab{Per-sample energy in sampling stage (digital)}
		        & \tcell{$\approx$ 158 nJ} & --- & ---\\
		        \tlab{Photon-number budget (optical)}
		        &---& \tcell{In the rescaled setting: $N_\text{res}$/$\lfloor n/2\rfloor \approx$ 2.30 (Nile-like), $\approx$1.18 (Motorcycle).}
		        & \tcell{Grid-sampler $N_\text{res}$ $+$ $M\sinh^2r_\mathsf{T}$ $+$ $\order{M}$ squeezers in SUM-gate interpolation; in total, $2.93$ photons per test mode for Nile-like and $0.470$ for Motorcycle.}\\
		        \tlab{Algorithmic limitation}
		        & \tcell{ --- }
		        & \tcell{Test set that can be processed at one shot; joint statistics only within a shot}
		        & \tcell{Noise $\sigma_\mathsf{T}$}\\
		        \tlab{Physical limitation}
		        & \tcell{ --- }
		        & \tcell{Photon loss, squeezing power}
		        & \tcell{Same as GOGP-net B}\\
		        \hline\hline
	        \end{tabular}
	        \end{table*}

	\subsection{Comparison}\label{sec:comparison}
		We now compare GOGP-net B and C, with the digital (silicon) implementation of the GP sampler in Table~\ref{tab:comparison}.
		We first clarify that there is no difference in time complexity between those implementations; all have the linear scaling.
		We also note that Gaussian circuits are efficiently simulable in classical computers \cite{Bartlett2002}.
		Hence, this is not the main target of this paper.
		We are interested in the difference in execution of the algorithm that results from the architectural characteristics, such as per-sample electronics, latency, per-sample energy, etc.
		We thus discuss these aspects below.

		All three implementations in Table~\ref{tab:comparison} have the per-problem computations in common.
		The sampling routine is compiled for the digital implementation, and the grid-sampler circuit is programmed for GOGP-net.
		In the test-input loading stage, one forms the interpolation matrix $W_*$ in the digital implementation.
		For GOGP-net B and C, one also needs to program the BS and SUM-gate interpolation circuits, respectively.

		After the pre-computation and test loading stages, drawing a sample $f^*$ on a standard computer requires $\order{n}+3M$ arithmetic operations; drawing $z$, the computation $u = L^{-\mathsf{T}}z$, and the addition $u + \beta$ all together cost $\order{n}$, and multiplication $W_*(u+\beta)$ costs $3M$ operations.
		The latency is set by the length-$n$ sequential chain of the back-substitution (${\sim}667$ ns for $n=10^4$ at a 15 GFLOPS \footnote{15 GFLOPS is a typical value of GFLOPS/core among top computers ranked in HPCG benchmark June 2026 \cite{Dongarra2013, HPCG}.}).
		When the cyclic reduction is in use, this latency reduces to $\approx 1.7$ ns.
		This estimation does not count time for memory allocation, communication between processors if parallelized, and so on, meaning that these numbers are latency lower bounds.
		
		On the other hand, in both GOGP-net B and C, one only performs homodyne measurements to obtain a random sample, meaning that no other arithmetic digital computation is required.
		The computational time in the sampling stage with cyclic reduction may be estimated to be $\approx 5.2$ ps for $n=10^4$ with the length of an optical element being $\approx 40\, \mu$m \footnote{Couplers of length $\approx 6 - 10\mu$m have been realized \cite{Ye2020, Su2025}. Noting that they are 50:50 couplers, two of them are necessary together with a phase shifter to have a reconfigurable optical element. In \cite{Chen2016}, the phase shifter part was designed to be of length 20 $\mu$m, suggesting us to set the length of the optical element to 40 $\mu$m.} and the refractive index being $1.5$.
		This estimation only counts the propagation time of light: active-gate response, source preparation, and homodyne integration are not included.
		This is because the first two should be taken into account for the initialization latency and the homodyne integration fully depends on the design of the electronics associated with the detector, which is out of our focus here.
		Thus, these estimates in the optical implementation should be considered as a latency lower bound.
		Although an experimental implementation is required for a like-for-like end-to-end comparison, it is suggested, within this comparison frame, that the optical implementation could perform more efficiently in practice.

		We also briefly estimate the per-sample energy for the GOGP-net in the sampling stage.
		Here we use two proxies. On the digital side we count the energy per arithmetic operation.
		On the optical side we count the resource-photon budget $N_\text{res}$ for squeezing and displacement.
		For the demonstration in Fig.~\ref{fig:demo} with the rescaled setting, $N_\text{res}$ for GOGP-net B is given by $16.1$ photons per shot for Nile-like and $7.09$ for Motorcycle.
		Note that the resource-photon budget associated with the displacements is excluded because their action can be transferred to the detector calibration.
		Thus, GOGP-net B can process the sampling on a single test point with $N_\text{res}/\lfloor n/2\rfloor \approx 2.30$ (Nile-like) and $\approx 1.18$ (Motorcycle) photons. 
		On the other hand, GOGP-net C requires $N_\text{res}/M = 2.93$ photons per test mode for Nile-like and $0.470$ for Motorcycle in the rescaled setting.
		This shows that the optical budget required per-test point is slightly more expensive than GOGP-net B, suggesting the need for choosing a suitable variant for the problem at hand.

		The corresponding quantity in the digital implementation would be the energy consumption associated with arithmetic operations, which can be estimated as $(\order{n}+3M) / \eta$, where $\eta$ is the energy efficiency with the unit of GFLOPS/watts.
		For $n=10^4$, $M = 100$, and $\eta=65$ GFLOPS/watts \footnote{This is a typical value among top ranked results in Green500 June 2026 \cite{Feng2007, Green500}.}, the energy consumption would be $\approx 158$ nJ.
		We emphasize that these figures cannot be directly compared between optical and digital systems; they are provided solely for reference to illustrate the characteristics of each.
		Furthermore, in both the digital and optical implementations, we consume more energy in practice: we need 
		pump lasers for squeezed-light generation, local oscillators, drivers for the active elements, detector electronics and digitization, and thermal stabilization on the optical side, and memory access, data movement, and Gaussian random-number generation on the digital side.
		Therefore, actual experiments are required for the direct comparison in energy consumption.

	        Finally, we note that the GOGP-net has algorithmic and physical limitations, while the digital side has essentially no such limitation. 
	        The algorithmic limitations are, as we mentioned in Sec.~\ref{sec:BSinterp} and Sec.~\ref{sec:SUMinterp}, the test input set that can be processed at once for the BS variant and the noise $\sigma_\mathsf{T}$ for the SUM-gate variant.
	        The physical limitations of the GOGP-net are mainly photon loss, squeezing power, and so on.
	        The squeezing power required may be moderated by the rescaling strategy demonstrated in the previous section.

\section{Discussion and conclusion}\label{sec:discussion}
	We proposed several optical implementations for the sampling algorithm from the Mat\'ern ($\nu = 1/2$) GP with the SKI method.
	The GP sampling algorithm we described exploits the band structure (tridiagonal structure) of the precision matrix, which is different from an existing efficient algorithm (named LOVE) \cite{Pleiss2018} where a low-rank approximation of the kernel matrix combined with the SKI is adopted.
	Our algorithm involves no approximation beyond the SKI itself, although it is limited to a specific kernel family, in contrast to LOVE.
	In terms of computational complexity, both the algorithms have the same linear scaling.

	Our contribution in this paper is thus not on the algorithm side, but on the architectural side: the optical implementations for the GP sampling utilizing the Gaussian optical nature.
	We show an improvement in sampling GPs from the architectural side, driven by the motivation of Beyond CMOS.

	To make our algorithm more flexible and useful, we here discuss how other kernels would be optically implemented.
	
	\emph{Interpolation} ---
	We have considered the linear interpolation, but it tends to yield a piecewise linear function as seen in Fig.~\ref{fig:demo}.
	In \cite{Wilson2015}, the cubic interpolation proposed in \cite{Keys1981} was used, which defines a sparse interpolation matrix $W$ with (at most) four nonzero entries in each row (see Appendix~\ref{appendix:SKI}).
	It hence does not hold anymore that $Q$ is tridiagonal and its Cholesky factorization can be calculated by the Thomas recursion (Eq.~\ref{eq:thomas}), meaning that our optical algorithm needs to be generalized.
	
	For a cubic interpolation matrix $W$, the precision matrix $Q$ becomes a band matrix with bandwidth being seven at most.
	The Cholesky decomposition of $k$-banded matrices can be carried out in $\order{nk^2}$ time, resulting in a lower triangular factor $L$ with lower band $p=(k+1)/2$.
	Thus, one can solve $L^\mathsf{T}u = z$ in $\order{np}$ by back substitution, implying that this is optically implementable.
	For the cubic interpolation ($p=4$), the optical grid sampling circuit would use $\order{np}$ SUM gates with $\order{np}$ depth.
	
	\emph{Input-dependent observation noise} ---
	In Fig.~\ref{fig:demo}, the model assumes one constant noise level $\sigma$, leading to an unnecessarily wide uncertainty band in some regions (for example, $x\leq 0.2$ in Motorcycle).
	This can be mitigated by introducing the input-dependent noise, which does not have to be Gaussian: $\tilde{K}_X \mapsto \tilde{K}'_X = \mathrm{diag}(\sigma_1^2, \sigma_2^2, \cdots, \sigma_N^2) + K_X$, which does not break our framework.
	Thus, one could perform GPs with the (non-Gaussian) input-dependent noise in our framework.

	\emph{Higher-order Mat\'ern kernel} ---
	Our algorithm is based on the Mat\'ern kernel with $\nu=1/2$, and one may want to perform the GP sampling with different $\nu$, i.e., higher-order Mat\'ern kernel \cite{Rasmussen2006}.
	It is nontrivial to load the higher-order kernel family in the optical system.
	However, the \emph{Mat\'ern} family on a 1D chain graph \cite{Borovitskiy2021} may be implemented straightforwardly since a band structure appears in the precision matrix $K_U^{-1}$ on a grid (see Appendix~\ref{appendix:graphMatern}).
	For instance, for $\nu=3/2$, $Q$ is pentadiagonal, and hence the Cholesky factor of $Q$ is then 3-lower-banded ($p=3$), resulting in the optical grid sampling circuit using $\order{np}$ SUM gates in $\order{np}$ depth.

	\emph{Quantum kernel} ---
	At last, we emphasize that it could be possible to extend our Gaussian framework to one in non-Gaussian optics, aiming for quantum advantages.
	For instance, if we embed our optical algorithm into a hybrid continuous-variable and discrete-variable (CV-DV) system \cite{Liu2026}, one could generate many different GPs in superposition using conditional operations.
	This can provide higher expressibility and would be utilized for, for example, the mixture model of GPs \cite{Tresp2000}.
	This CV-DV setting would offer a resource-efficient implementation of the GP mixture as it could be realized over exponentially fewer physical resources, although careful investigation is necessary.

	In conclusion, we proposed several optical implementations for the GP sampling algorithm with the Mat\'ern-(1/2) kernel using Gaussian optics and showed that our implementations can be systematically generalized for other different kernels.
	This suggests that Gaussian optics offers an effective and efficient platform for the sampling task.
	Therefore, our result contributes to the efficient realization of GPs from the architectural perspective.

\acknowledgments{
JH acknowledges support from the National Research Foundation of Korea (NRF) funded by the Ministry of Science and ICT (RS-2023-NR068116, RS-2025-03532992), from the Korea Health Industry Development Institute (KHIDI) funded by the Ministry of Health and Welfare through the Korean ARPA-H Project (RS-2025-25456722), from the Institute for Information \& Communications Technology Promotion (IITP) funded by the Korean government (MSIP) (No. 2019-0-00003), and from the Yonsei University Research Fund (2025-22-0140).
A.H, W.M and K.N work in this project was partly supported by the MEXT Quantum Leap Flagship Program (MEXT Q-LEAP) under Grant No. JPMXS0118069605 and the JST Moonshot R\&D Program Japan Grant Number JPMJMS256E. \\
\textbf{Data availability}: The datasets (the annual Nile-flow record \cite{Durbin2012} and Silverman's motorcycle-crash data \cite{Silverman1985}) are open sourced. The numerical simulation code and results are available upon reasonable request.\\
\textbf{AI Usage Statement}: The authors used Anthropic's Claude for idea verification through interactive discussion and for polishing the language of selected passages. All scientific content, derivations, numerical results, and conclusions are the authors' own, and the authors take full responsibility for the manuscript.
}

\appendix

\section{The SKI approximation}\label{appendix:SKI}
	The SKI \cite{Wilson2015} method replaces the exact kernel matrices by interpolation from the kernel on a regular grid $U$ of length $n$: $U_{j+1} - U_j = \Delta u$ for $j=0, \cdots, n-2$.
	For a training input $X_j$ lying in the segment $[U_{a_j},U_{a_j+1}]$, the linear interpolation assigns the weights
	\begin{equation}\label{eq:LinInterp}
        		W_{j, a_j} = \frac{U_{a_j+1} - X_j}{\Delta u},\quad W_{j,a_j+1} = \frac{X_j - U_{a_j}}{\Delta u},
	\end{equation}
	and zero elsewhere, so each row of $W$ has two nonzero entries.
	The approximation $k(X_i,X_j)\approx\sum_{a,b}W_{i,a}(K_U)_{a,b}W_{j,b}$ then gives Eqs.~\ref{eq:ski1}--\ref{eq:ski2}.
	
	Other interpolation methods can also be adopted, such as the cubic interpolation \cite{Keys1981}: with $s_j = (X_j - U_{a_j})/\Delta u$, for $j$ such that $1 \leq a_j \leq n-3$,
	\begin{eqnarray}
        		W_{j, a_j-1} &=&  (-s^3 + 2s^2 - s)/2 = w_0,\nonumber\\
		W_{j, a_j} &=& (3s^3 - 5s^2 + 2)/2 = w_1, \nonumber\\
		W_{j, a_j+1} &=&  (-3s^3 + 4s^2 + s)/2 = w_2,\nonumber\\
		W_{j, a_j+2} &=& (s^3 - s^2)/2 = w_3, \nonumber
	\end{eqnarray}
	and when $a_j = 0$ or $n-2$,
	\begin{eqnarray}
        		W_{j, a_j-1} &=& \begin{cases} 0 & (a_j = 0) \\ w_0+w_3 & (a_j = n-2)\end{cases},\nonumber\\
		W_{j, a_j} &=& \begin{cases} 3w_0 + w_1 & (a_j = 0)\\ w_1-3w_3 & (a_j = n-2)\end{cases}, \nonumber\\
		W_{j, a_j+1} &=& \begin{cases} w_2 - 3w_0 & (a_j = 0)\\ w_2 + 3w_{3} & (a_j = n-2)\end{cases} ,\nonumber\\
		W_{j, a_j+2} &=& \begin{cases} w_0 + w_3 & (a_j = 0) \\ 0 & (a_j = n-2)\end{cases}. \nonumber
	\end{eqnarray}
	For this interpolation, there are at most four nonzero entries in each row of $W$.

\section{Kernel construction}\label{appendix:kernel}
	The Mat\'ern-(1/2) kernel is $k(x,x')=s^2 e^{-|x-x'|/\ell_{\mathrm{c}}}$, with variance $s^2$ and correlation length $\ell_{\mathrm{c}}$ (subscript to distinguish it from the Cholesky subdiagonals $\ell_i$).
	On the grid, define the correlation between neighboring grid points
	\begin{equation}\label{eq:phidef}
        		\varphi := e^{-\Delta u/\ell_{\mathrm{c}}}\in(0,1),\qquad (K_U)_{ij}=s^2\varphi^{|i-j|}.
    	\end{equation}
	It is known \cite{Allevius2018, Lindsey2004} that the inverse of $K_U$ has a tridiagonal form explicitly given by
    	\begin{equation}\label{eq:ar1inv}
        		K_U^{-1}=\frac{1}{s^2(1-\varphi^2)}
        		\begin{pmatrix}
        		1 & -\varphi & & \\
        		-\varphi & 1{+}\varphi^2 & \ddots & \\
         	& \ddots & \ddots & -\varphi\\
         	& & -\varphi & 1
        		\end{pmatrix}.
    	\end{equation}

\section{Structural reduction}\label{appendix:reduction}

    	\emph{Proof of Proposition~\ref{prop:red}.}
    	The Woodbury identity applied to $Q$ of (\ref{eq:Q}) gives
    	\begin{equation}
        		Q^{-1}=K_U-K_U W^\T\,\tilde{K}_X^{-1}\,WK_U ,
    	\end{equation}
    	with $\tilde{K}_X=\sigma^2 I+WK_UW^\T$; sandwiching with $W_*(\cdot)W_*^\T$ and comparing with (\ref{eq:postsigma}) under (\ref{eq:ski1})--(\ref{eq:ski2}) yields (\ref{eq:redSigma}).
    	For the mean, the Woodbury identity applied to $\tilde{K}_X$ gives $\tilde{K}_X^{-1}=\sigma^{-2}I-\sigma^{-4}WQ^{-1}W^\T$, and, using $\sigma^{-2}W^\T W=Q-K_U^{-1}$, we have
    	\begin{equation}
        	W^\T\tilde{K}_X^{-1}=\sigma^{-2}K_U^{-1}Q^{-1}W^\T.
    	\end{equation}
    	Multiplying $W_*K_U$ from left yields (\ref{eq:redmu}). \hfill$\square$

\section{Parallel cyclic reduction}\label{appendix:CR}
	First, we explain the back substitution method to solve $L^\mathsf{T}u = z$ and its optical implementation.
	Since $L^\mathsf{T}$ is upper bidiagonal, we have
	\begin{eqnarray}\label{eq:LTuz}
		d_{n-1}u_{n-1} &=& z_{n-1},\nonumber\\
		d_{n-2}u_{n-2} + \ell_{n-1}u_{n-1} &=& z_{n-2},\nonumber\\
		\vdots\\
		d_{0}u_{0} + \ell_{1}u_{1} &=& z_{0}.
	\end{eqnarray}
	Then, one can solve the linear system by starting from the top equation, obtaining $u_{n-1} = z_{n-1}/d_{n-1}$, substituting it to the next equation, and proceeding the substitution until the bottom equation.
	
\begin{figure}[b]
		\centering
		\includegraphics[width=8cm]{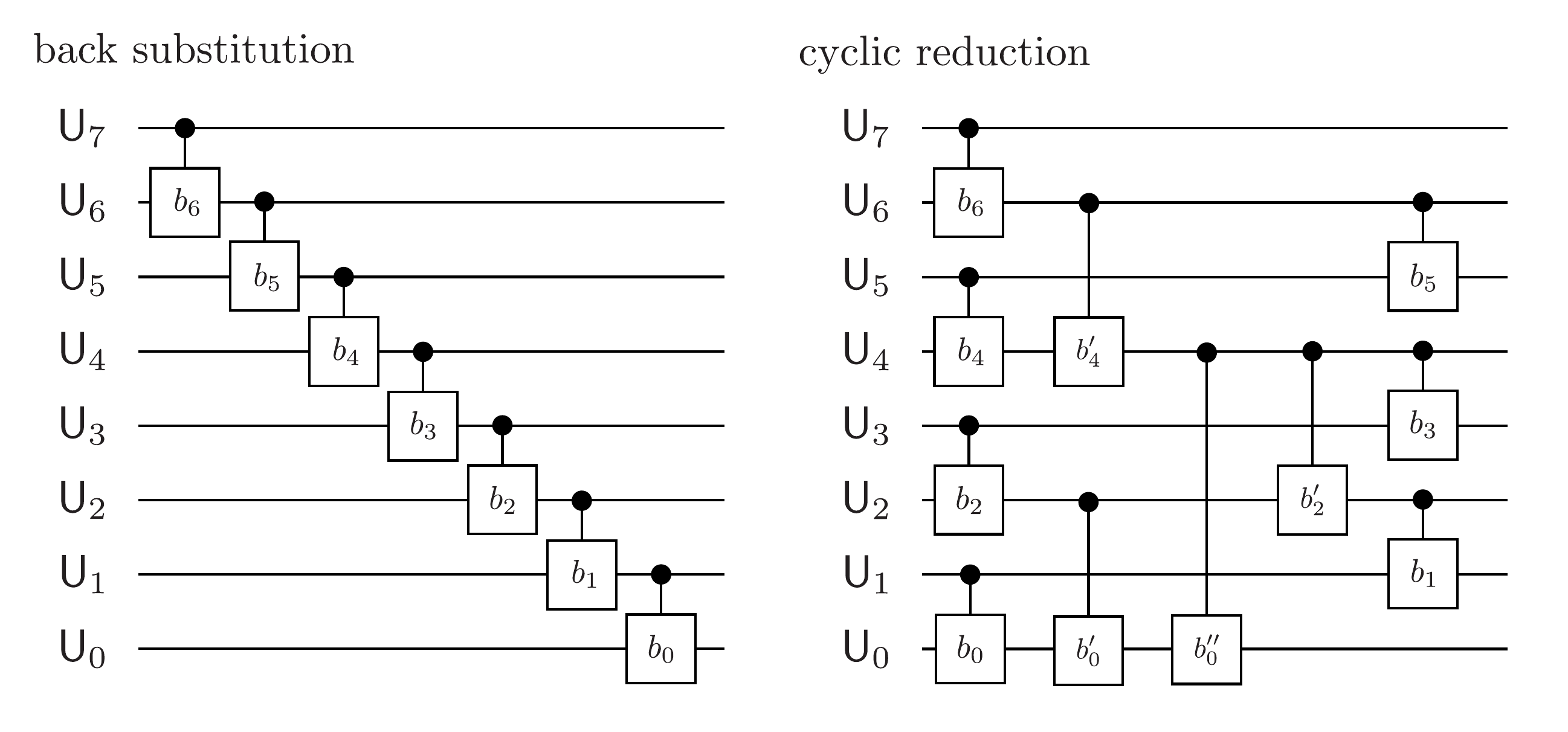}
		\caption{The alignments of SUM gates required in the back-substitution and cyclic reduction methods for $n=8$. The controlled gate with parameter $g_\text{c}$ inside of the white box represents a SUM gate with coupling $g$, whose action is given by $\hat{x}_\text{c} \mapsto \hat{x}_\text{c},\ \hat{x}_\text{t} \mapsto \hat{x}_\text{t} + g_\text{c}\hat{x}_\text{c}$, where $\hat{x}_\text{c/t}$ is the position quadrature in the control/target mode.}\label{fig:circuit_solve_linsys}
	\end{figure}

	We implement this back substitution optically as follows.
	The last grid mode is initialized to the squeezed vacuum with $r = -\ln(\sqrt{2}/d_{n-1})$.
	Applying a SUM gate, whose action is given by
    	\begin{equation}
        		(\hat{x}_{\mathsf{U}_{n-1}}, \hat{x}_{\mathsf{U}_{n-2}}) \mapsto (\hat{x}_{\mathsf{U}_{n-1}}, \hat{x}_{\mathsf{U}_{n-2}} + b_{n-2}\hat{x}_{\mathsf{U}_{n-1}}),
    	\end{equation}
	$b_{n-2} = -\ell_{n-1}/d_{n-2}$,
	to the $(n-1)$-th mode and the $(n-2)$-th mode initialized to the squeezed vacuum with $r = -\ln(\sqrt{2}/d_{n-2})$,
	the $(n-2)$-th mode follows the same statistics as $u_{n-2} = \frac{1}{d_{n-2}} z_{n-2} - \frac{\ell_{n-1}}{d_{n-2}}u_{n-1}$.
	By iterating this, one obtains a ladder of SUM gates that implements the back substitution algorithm.
	The ladder part is depicted in Fig.~\ref{fig:circuit_solve_linsys} for $n=8$.
	
	The back substitution algorithm requires $\order{n}$ steps, but it can be reduced to $\order{\log n}$ steps by the parallel cyclic reduction \cite{Tolmachev2025}.
	The linear equations of Eq.~\ref{eq:LTuz} have the following form:
    	\begin{equation}\label{eq:linrec}
        		u_i = a_i + b_i u_{i+1}, \ \ a_i = z_i/d_i, \ \ b_i=-\ell_{i+1}/d_i,
    	\end{equation}
	for $i=0, 1, \cdots, n-1$ with $b_{n-1}=0$.
	Assume $n$ is a power of 2, $n=2^m$, for simplicity.
	The cyclic reduction method combines neighbouring equations of Eq.~\ref{eq:linrec}, that is, for the equations $i=2k, 2k+1$, we eliminate $u_{2k+1}$ and obtain
    	\begin{eqnarray}\label{eq:reduced}
		u_{2k} &=& (a_{2k} + b_{2k}a_{2k+1}) + (b_{2k}b_{2k+1})u_{2k+2}\nonumber\\
		&=& a'_{2k} + b'_{2k}u_{2k+2},
    	\end{eqnarray}
	yielding a linear system with $n/2$ unknowns $u_{2k}\ \ (k=0, 1, \cdots, n/2-1)$.
	Iterating this reduction $m$ times, one obtains $u_0 = a' + b' u_{2^m-2}$ with some constants $a'$ and $b'$, meaning that one can compute $u_0$ by substituting $u_{2^m-2} = a_{2^m-2} + b_{2^m-2} z_{2^m-1}/d_{2^m-1}$.
	During this reduction, one also obtains $u_k$ for $k=2^{m-1}, 2^{m-1} + 2^{m-2}, 2^{m-1} + 2^{m-2} + 2^{m-3}, \cdots, 2^m-2$, which all are even numbers.
	Using the $u_k$'s, other $u_l$ with even $l$ can be computed by substitution in $\max(m-2, 0)$ steps.
	The other unknowns $u_j$ with odd $j$ can then be obtained by substitution in one step, showing that the linear equation system $L^{\mathsf{T}}u = z$ can be solved in $2\log_2n - 1$ steps.
	This reduction method can be optically implemented with SUM gates since the linear equations that appear in each step of reduction always have the same form as Eq.~\ref{eq:linrec} as Eq.~\ref{eq:reduced} suggests.
	The alignment of those SUM gates is shown in Fig.~\ref{fig:circuit_solve_linsys} for $n=8$.

\section{Proof of Theorem~\ref{thm:sample}}\label{appendix:optics}
    	Stages (S1) and (S2) compose into the map for the position quadratures
    	\begin{equation}\label{eq:G}
        		\hat{x}_\mathsf{U} \mapsto G\,\hat{x}_\mathsf{U},
        		\qquad
        		G=\sqrt{2}\,L^{-\T},
   	\end{equation}
    	acting on vacuum ($\mathrm{Cov}=\tfrac{1}{2}I_n$), so the output position covariance is
    	\begin{equation}\label{eq:Vx}
        		V_x=\tfrac{1}{2}GG^\T=L^{-\T}L^{-1}=Q^{-1}.
    	\end{equation}
    	The displacements in (S3) add the shift $\beta$, so the output mean is $\beta$.
	The position homodyne measurement in (S4) therefore returns $g=\beta+u$ with $u\sim\mathcal{N}(0,Q^{-1})$, exactly.
	The statement for $f_*$ follows from the classical post-processing $f^*=W_*g$ (so $\mathrm{Cov}(f_*)=W_*Q^{-1}W_*^\T$, $\mathbb{E}f_*=\mu^*$). \hfill$\square$

\section{Construction of the SUM-gate interpolation circuit}\label{appendix:SUMinterp}
	The SUM-gate interpolation circuit implements the following transformation:
	\begin{equation}
		(\hat{x}_\mathsf{U}, \hat{x}_\mathsf{T}) \mapsto (\hat{x}_\mathsf{U}, W_*\hat{x}_\mathsf{U} + \hat{x}_\mathsf{T}),
	\end{equation}
	which can be realized with SUM gates.

	First, we focus on the $j$-th test mode:
	\begin{equation}\label{eq:Wstar_j}
		(\hat{x}_\mathsf{U}, \hat{x}_{\mathsf{T}_j}) \mapsto (\hat{x}_\mathsf{U}, w_j\hat{x}_{\mathsf{U}_{a_j}} + (1-w_j)\hat{x}_{\mathsf{U}_{a_j+1}} + \hat{x}_{\mathsf{T}_j}).
	\end{equation}
	As a SUM gate $\mathsf{SUM}_{k \rightarrow j}(g_\text{c})$ transforms quadratures as
	\begin{equation}
		\hat{x}_j \mapsto \hat{x}_j + g_\text{c} \hat{x}_k,\ \ \hat{p}_k \mapsto \hat{p}_k - g_\text{c} \hat{p}_j,
	\end{equation}
	one can prepare Eq.~\ref{eq:Wstar_j} by applying two SUM gates,
	\begin{equation}
		\mathsf{SUM}_{a_j \rightarrow j}\left(w_j\right),\ \text{and}\  \ \mathsf{SUM}_{a_j+1 \rightarrow j}\left(1-w_j\right).
	\end{equation}
	Thus, the SUM-gate interpolation circuit can be constructed by aligning those two SUM gates per test mode, resulting in a circuit of depth at most $2M$ with $2M$ SUM gates.

\section{Simulation details}\label{appendix:simulation}
	We summarize the numerical details of the demonstrations associated with Fig.~\ref{fig:demo}.
	The Motorcycle dataset consists of 133 data points, and we split it into the training data of size 25, the validation data of size 10, and the test data of size 98.
	Meanwhile, the Nile-like dataset is a synthetic one; we generate 100 points from the following function over the range $[0, 1]$,
	\begin{eqnarray}
		f(x) = \begin{cases} 1100 + 50\sin\frac{99x}{14} & 0\leq x < 27/99 \\ 850 + 30\cos\frac{99(x-27/99)}{12} & 27/99 \leq x \leq 1 \end{cases},\nonumber \\
	\end{eqnarray}
	with the Gaussian noise whose standard deviation is 25, that is, $Y = f(X) + 25\epsilon$ with $\epsilon \sim \mathcal{N}(0, 1)$.
	Then the 100 points are split into the training data of size 25, the validation data of size 10, and the test data of size 65.
	The data points are normalized with StandardScaler in scikit-learn \cite{scikit-learn}, as a common manner for pre-processing.
	In the demonstration of Fig.~\ref{fig:demo}, we computed $\mu^*$ and $\Sigma^*$ for all those data points together in each dataset: $M = 100$ for the Nile-like dataset and $M = 133$ for the Motorcycle dataset.

	The other parameters we have are the number of the grid points $n$, the observation error $\sigma$, and the kernel parameters $\varphi$ and $s$, which are set as
	\begin{eqnarray}
		&& (n, \sigma^2, \varphi, s) \nonumber \\
		&&= \begin{cases} (15, 0.0386, 0.458, 0.766) & \text{for Nile-like} \\ (13, 0.159, 0.371, 1.00) & \text{for Motorcycle}\end{cases}.\nonumber \\
	\end{eqnarray}
	The hyperparameters $\sigma, \varphi$, and $s$ are optimized through the gradient-based minimization of the GP loss function \cite{Rasmussen2006}.
	After those parameters are fixed, we now construct the GOGP-net.
	The optical parameters are summarized in Table~\ref{table:optical_params}.
	
	\begin{table}[tb]
	\centering
	\begin{tabular}{|c||c|c|}
		\hline
		data & Nile-like & Motorcycle \\
		& ($n=15, M=100$) & ($n=13, M=133$)\\\hline\hline
		$N_\text{Sq}$ (A) & $46.4$ & $11.3$ \\
		 \ \ \ \ \ \ (C) & 276 & 48.5\\\hline
		$N_\text{SUM}$ (A) & $1.96\times 2$ & $0.197 \times 2$ \\
		\ \ \ \ \ \ \ \ \ (C) & $16.7 \times 2$ & $22.6 \times 2$ \\\hline
		$N_\text{D}$ & $7.19 /2$ & 3.73/2 \\\hline
		power for  & (min) 0.323 & (min) 0.476 \\
		squeezed vacua [dB] &  (max) 16.8  & (max) 11.3\\
		(A) & (med.) 11.1  & (med.) 6.18 \\\hline
		power for & (min) 2.28$\times 10^{-2}$ & (min) 2.59$\times 10^{-2}$ \\
		SUM gates [dB] & (max) 8.52 & (max) 2.12\\
		(A) & (med.) 0.614 & (med.) 0.336 \\
		\hline
		\hline
		data & Nile-like & Motorcycle \\
		& (rescaled) & (rescaled)\\\hline\hline
		$N_\text{Sq}$ (A) & $12.2$ & $6.70$ \\
		 \ \ \ \ \ \ (C) & 276 & 48.5\\\hline
		$N_\text{SUM}$ (A) & $1.96\times 2$ & $0.197 \times 2$ \\
		\ \ \ \ \ \ \ \ \ (C) & $0.645 \times 2$ & $3.59 \times 2$ \\\hline
		$N_\text{D}$ &  $186 /2$ & 23.5/2 \\\hline
		power for  & (min) 0.548 & (min) $6.79\times 10^{-2}$ \\
		squeezed vacua [dB] &  (max) 13.8  & (max) 10.4\\
		(A) & (med.) 3.01 & (med.) 2.54 \\\hline
		power for & (min) 2.28$\times 10^{-2}$ & (min) 2.59$\times 10^{-2}$ \\
		SUM gates [dB] & (max) 8.52 & (max) 2.12\\
		(A) & (med.) 0.614 & (med.) 0.336 \\
		\hline
	\end{tabular}
	\caption{Optical parameters used for the demonstrations in Fig.~\ref{fig:demo}. $N_\text{Sq}$, $N_\text{SUM}$, and $N_\text{D}$ denote the per-shot resorce-photon budget required for the squeezing vacua, SUM gates in cyclic reduction, and displacement gates, respectively. For $N_\text{Sq}$ and $N_\text{SUM}$, the parameter value of the grid sampler circuit is shown in the first row (A) and that of the SUM interpolation part is in the second row (C). (med.) indicates the median.}\label{table:optical_params}
	\end{table}

	We conducted the GP with the RBF kernel using scikit-learn python library \cite{scikit-learn}.
	We adopted the RBF kernel combined with the White kernel and performed the training and inference using the function ``GaussianProcessRegressor''.
	The function has a regularizing hyperparameter $\alpha$.
	We set it to 0.06 for Nile-like and 0.26 for Motorcycle, which were found to minimize the GP loss within the grid search.

\section{Higher-order Mat\'ern kernels}\label{appendix:graphMatern}
	The precision matrix of the Mat\'ern kernel family on a graph $G$ may be given \cite{Borovitskiy2021} by
	\begin{equation}
		Q_\nu = \left(\frac{2\nu}{\ell_\text{c}}I + \Delta_G\right)^{\nu+1/2},
	\end{equation}
	where $\Delta_G$ is the Laplacian matrix of the graph $G$.
	As we consider the 1D grid, the Laplacian is tridiagonal, introducing a band structure in $Q_\nu$ as $Q_\nu$ is an integer power of the tridiagonal matrix.
	For example, $Q_{\nu=3/2}$ is a squared matrix of the tridiagonal matrix $(2\nu/\ell_\text{c})I + \Delta_G$, which is pentadiagonal.

\newpage
%

\end{document}